\documentclass[twocolumn,tighten,times,usenatbib]{aastex701}

\usepackage{amsmath}
\usepackage{physics}
\usepackage{comment}
\usepackage{enumitem}
\usepackage[version=4]{mhchem}

\begin{document}

\title{Accretion streamers in a distributed protostellar envelope}

\author[orcid=0000-0001-9936-6165]{Emilio Tejeda}
\affiliation{SECIHTI - Instituto de F\'{i}sica y Matem\'{a}ticas, Universidad Michoacana de San Nicol\'{a}s de Hidalgo, Ciudad Universitaria, 58040 Morelia, Mich., Mexico}
\email[show]{emilio.tejeda@umich.mx}

\author[orcid=0000-0003-1480-4643]{Roberto Galv\'an-Madrid}
\affiliation{Instituto de Radioastronom\'{i}a y Astrof\'{i}sica, Universidad Nacional Aut\'{o}noma de M\'{e}xico, Morelia 58089, Mich., Mexico}
\email{r.galvan@irya.unam.mx}

\author[orcid=0000-0002-3972-1978, sname='Pineda', gname='Jaime']{Jaime E. Pineda}
\affiliation{Max Planck Institute for Extraterrestrial Physics (MPE), Gießenbachstraße 1, 85748 Garching bei München, Germany}
\email{jpineda@mpe.mpg.de}

\begin{abstract}
Accretion streamers are usually interpreted with ballistic streamline models
that place all the gravitating mass at a central point. That assumption fails
whenever the envelope holds a mass comparable to or larger than that of the
protostar. We present a streamer model that follows a fluid element falling
through a spherically symmetric, power-law envelope, subject to radiation
pressure and ram-pressure drag, and we apply it to representative low- and
high-mass protostellar systems. A distributed envelope pulls less strongly than
a point mass equal to the total, so the streamer follows a wider trajectory,
with a pericenter larger by a factor of two or more in our examples. The
difference grows as the stellar mass fraction decreases and as the density
profile becomes shallower. Radiation pressure moves the pericenter further
outward, which matters only for luminous high-mass protostars. Drag moves it
inward, by an amount set by the envelope column swept along the path relative to
the column of the streamer. A Keplerian streamline fitted to such a trajectory
returns a mass between the protostellar mass and the total. In our examples it
exceeds the former by factors of about one to five and recovers one fifth to one
half of the latter, with a smaller bias for streamers that turn closer to the
star. The model has degeneracies, since different pairs of parameters give the
same pericenter. The hardest to break is between the stellar mass fraction and
the density index, which an independent measurement of the protostellar mass
resolves.
\end{abstract}


\section{Introduction}
\label{sec:intro}

Protostars do not gather mass through smooth, spherically symmetric inflow.
High-resolution observations of star-forming regions instead reveal narrow,
elongated channels of infalling gas, known as accretion streamers, that connect
the large-scale envelope directly to the circumstellar disk. Resolved on scales
of $10^3$ to $10^4$~au around low-mass protostars \citep{Pineda2020,
SeguraCox2020, ValdiviaMena2022, Thieme2022,Flores2023}, these streamers are
dynamically significant: an individual streamer can deliver mass at a rate
comparable to the total protostellar accretion rate and supply angular momentum
that differs in both magnitude and orientation from the established disk
\citep{Kuffmeier2020, Pineda2023}. They may also be common rather than
exceptional, with candidates found toward some $40$ percent of young stellar
objects in a clustered region, rising to $60$ percent among the embedded sources
\citep{ValdiviaMena2024}.

The same phenomenon appears in the high-mass regime. Interferometric
observations of OB cluster-forming regions show filamentary or spiral flows
feeding star-forming clumps at multiple scales \citep{GalvanMadrid2010, Liu2015,
TrevinoM2019, Hacar2025, Salinas2026}, as expected in the dynamical star
formation scenarios of collapsing molecular clouds
\citep{VazquezSemadeni2019,Smith2020,Padoan2020}. Elongated accretion flows,
similar to the low-mass streamers, have been reported in a growing number of
massive protostellar systems
\citep{Maud2017,Izquierdo2018,FernandezLopez2023,Olguin2025,Weng2026}.

The standard tool for interpreting these structures is a ballistic streamline
model. Following \citet{Ulrich1976} and \citet{CassenMoosman1981}, gas is
treated as a set of non-interacting parcels falling on Keplerian orbits toward a
central point mass, an approach extended to rotating collapse by
\citet{Terebey1984} and given closed-form solutions for a finite cloud by
\citet{Mendoza2009}. Comparing such a streamline with an observed
position-velocity structure yields the trajectory, the infall timescale, and a
central mass \citep{Sakai2014, Pineda2020, Gupta2024}. The approach is well
founded wherever the protostar dominates the potential at the radii the streamer
samples.

That condition fails wherever the envelope still holds a mass comparable to that
of the star it is forming, so that a parcel falling through it is subject to a
gravitating mass that decreases as it travels inward. This is a condition on the
evolutionary stage rather than on stellar mass. It applies to a Class 0
protostar embedded in its dense core as much as to a massive protostar fed from
clump scales \citep{Pineda2023,Tobin2024,Beuther2025}.

A second effect is specific to luminous sources, for which radiation pressure on
dust offsets part of the stellar gravity
\citep{WolfireCassinelli1987,Tanaka2017,KuiperHosokawa2018,Rosen2020}. A third
effect is that a streamer does not fall through empty space. It moves
supersonically through the envelope gas, and the ram pressure of that gas brakes
it once the envelope column swept along the path becomes comparable to the
column of the streamer itself, as for a cloud overrun by a flow
\citep{KleinMcKeeColella1994}. Unlike gravity and radiation pressure, this drag
removes angular momentum, so it can bring material closer to the star than its
initial angular momentum would allow.

Both the first and the third effect were anticipated by \citet{Pineda2020} for
the Per-emb-2 streamer. Their fit called for less specific angular momentum in
the inner part of the streamer than in the outer part, a possible sign of
angular momentum loss, and they pointed out that the enclosed mass was not
allowed to vary with radius. None of the three is present in the streamline
models currently in use.

In this work, we develop a streamer model that retains the single-parcel
description but replaces the central point mass with a spherically symmetric
envelope of arbitrary density index, adds radiation pressure through a general
Eddington factor, and includes ram-pressure drag against the ambient gas. The
motion remains planar, and the problem reduces to two ordinary differential
equations governed by six dimensionless parameters. The model is implemented in
the public code \textsc{bstream}.\footnote{\url{https://github.com/e-tejeda/b-stream/}}

The paper is in two parts. Sections~\ref{sec:model} and~\ref{sec:analysis}
present the model and its behavior with the parameters treated as free; the
physical processes behind them are sketched only far enough to motivate the
functional forms and the ranges. Section~\ref{sec:params} then fixes the
parameters to observationally motivated values and applies the model to low- and
high-mass systems. Section~\ref{sec:discussion} discusses what the model adds
and where its limitations lie, and Section~\ref{sec:conclusions} summarizes our
conclusions.

\section{Theoretical model}
\label{sec:model}

\subsection{Assumptions}
\label{subsec:assumptions}

The model follows a single fluid element of the streamer, which we call the
parcel, under the following assumptions.

\begin{enumerate}[itemsep=0cm, topsep=0cm, leftmargin=0.4cm]
    \item \textbf{Spherically symmetric background.} The protostar and envelope
    mass distribution is only a function of $r$, and the parcel is a test
    particle: its mass is negligible compared with the enclosed mass, and it
    does not perturb the background. Disk gravity, streamer self-gravity, and
    departures from spherical symmetry \citep[e.g., flashlight
    effect,][]{Yorke2002, Krumholz2009} are neglected.

    \item \textbf{Static envelope.} The envelope is at rest and does not evolve.
    Its density and enclosed mass $M(r)$ are fixed in time, and the parcel moves
    through it without changing it. Any motion of the envelope would change the
    velocity of the parcel relative to the gas, and with it the drag.

    \item \textbf{No pressure forces.} The parcel is acted upon only by gravity,
    radiation pressure, and drag. Thermal pressure gradients are omitted,
    because the infall is supersonic by roughly an order of magnitude and
    pressure forces are then about a hundred times smaller than gravity. We call
    the motion ballistic when gravity acts alone, without radiation pressure or
    drag.

    \item \textbf{A single streamline.} We integrate the path of one fluid
    element \citep[e.g.,][]{Ulrich1976,Mendoza2009}, and identify it with the
    streamer as a whole.
\end{enumerate}

The last assumption governs how to interpret the model. We follow a fluid
element whose size and density enter only through the drag term, where they set
the column of the streamer. Identifying its path with the whole streamer assumes
that every element starts from the same conditions, so that the streamer is a
steady flow along a single curve and position along it maps onto time since
launch. A real spread in launch conditions would produce a bundle of neighboring
trajectories with a width and a velocity dispersion, of which we model the mean
path only.

\subsection{Envelope structure}
\label{subsec:envelope}

Under spherical symmetry, the gravitational force on a parcel at radius $r$
depends only on the mass enclosed within $r$, the sum $M_* + M(r)$ of the
central protostellar mass $M_*$ and the enclosed envelope mass $M(r)$. This sum
reaches the total mass of the system, $M_{\text{tot}} = M_* + M_{\text{env}}$,
only outside the envelope radius $R_{\text{env}}$, and we reserve $M_{\text{tot}}$ 
for that constant
throughout.

The envelope follows a power-law density profile with a flat central core of
radius $R_{\text{in}}$,
\begin{equation}
    \rho(r) =
    \begin{cases}
        \rho_0 & r \le R_{\text{in}}, \\[2pt]
        \rho_0 \left(r/R_{\text{in}}\right)^{-p} & R_{\text{in}} < r \le R_{\text{env}},\\[2pt]
        0 & r > R_{\text{env}},
    \end{cases}
\label{eq:density}
\end{equation}
where $\rho_0$ is the core density and $p > 0$ is the density index. The core
removes the singularity that a pure power law would have at the origin. We quote
number densities throughout, $n = \rho/\mu_{\ce{H2}} m_{\ce{H}}$, adopting the
mean molecular weight per hydrogen molecule $\mu_{\ce{H2}} = 2.8$
\citep{Kauffmann2008}, so that $n$ is the \ce{H2} number density and is directly
comparable with values quoted from continuum and line observations.

Integrating Equation~\eqref{eq:density} over a spherical volume gives
\begin{equation}
    M(r) =
    \begin{cases}
        M_{\text{in}} \left(r/R_{\text{in}}\right)^3 & r \le R_{\text{in}}, \\[4pt]
        M_{\text{in}} \, \mathcal{M}_p\!\left(r/R_{\text{in}}\right)  & R_{\text{in}} < r \le R_{\text{env}}, \\[4pt]
        M_{\text{env}} & r > R_{\text{env}},
    \end{cases}
    \label{eq:menc}
\end{equation}
with $M_{\text{in}} = \tfrac{4}{3}\pi \rho_0 R_{\text{in}}^3$ the core mass and
\begin{equation}
    \label{eq:mass_growth}
    \mathcal{M}_p(x) =
    \begin{cases}
        1 + \dfrac{3}{3-p} \left( x^{3-p} - 1 \right) & p \neq 3, \\[8pt]
        1 + 3 \ln x & p = 3,
    \end{cases}
\end{equation}
where $x = r/R_{\text{in}}$ is the radius in units of the core radius. The
dimensionless function $\mathcal{M}_p$ measures the mass growth of the envelope
in units of the core mass. Since $\mathcal{M}_p(1) = 1$, evaluating
Equation~\eqref{eq:menc} at $R_{\text{env}}$ fixes the core density from the
observable pair $(M_{\text{env}}, R_{\text{env}})$,
\begin{equation}
\label{eq:rho_0}
\rho_0 = \frac{3 \, M_{\text{env}}}
              {4\pi R_{\text{in}}^3 \, \mathcal{M}_p\!\left(R_{\text{env}}/R_{\text{in}}\right)},
\end{equation}
or, in number density,
\begin{equation}
\label{eq:n_0}
n_0 = \frac{3\times10^{10}~\text{cm}^{-3}}{\mathcal{M}_p}
      \left(\frac{M_{\text{env}}}{M_{\odot}}\right)
      \left(\frac{R_{\text{in}}}{100~\text{au}}\right)^{-3} .
\end{equation}

Here $\mathcal{M}_p$ is evaluated at $x = R_{\text{env}}/R_{\text{in}}$. For
$x \gg 1$ and $p < 3$, Equation~\eqref{eq:mass_growth} reduces to
$\mathcal{M}_p(x) \simeq 3\,x^{3-p}/(3-p)$, and then
\begin{align}
\label{eq:n_0_approx}
n_0 \simeq{}& (3-p)\times10^{10}~\text{cm}^{-3}
      \left(\frac{M_{\text{env}}}{M_{\odot}}\right) \nonumber \\
      &\times \left(\frac{R_{\text{in}}}{100~\text{au}}\right)^{-3}
      \left(\frac{R_{\text{in}}}{R_{\text{env}}}\right)^{3-p} .
\end{align}
Values for the two systems considered in this work are given in
Table~\ref{tab:fiducial}.

\subsection{Equations of motion}
\label{subsec:eom}

The parcel obeys
\begin{equation}
    \label{eq:eom}
    \dv[2]{\vec{r}}{t} = \vec{a}_{\text{grav}} + \vec{a}_{\text{drag}},
\end{equation}
with $\vec{a}_{\text{grav}}$ the net radial acceleration from gravity and
radiation, and $\vec{a}_{\text{drag}}$ the ram-pressure deceleration.

\subsubsection{Gravity and radiation}
\label{subsec:grav_rad}

The net radial acceleration from gravity and radiation is
\begin{equation}
\label{eq:a_grav}
\vec{a}_{\text{grav}} = -\frac{G}{r^3}
\left\{ M_*\left[1-\Gamma(r)\right] + M(r) \right\} \vec{r},
\end{equation}
where $\Gamma(r)$ is the ratio of the radiative to the gravitational force of
the central source. Radiation pressure offsets part of the gravity of the star
but not that of the envelope. Provided $\Gamma \le 1$, the net attraction
therefore cannot fall below that of the enclosed envelope mass $M(r)$.

Dust opacities in the ultraviolet and optical exceed those in the infrared by
two to three orders of magnitude \citep{Draine2003}. In an optically thick
envelope, direct stellar radiation is therefore absorbed close to the star. Its
optical depth reaches unity at a radius
\begin{align}
\label{eq:r_tau}
r(\tau_* = 1) &= \frac{1}{\kappa_*\,\mu_{\ce{H2}} m_{\ce{H}}\, n_0} \nonumber \\
&\simeq 0.71~\text{au}
\left(\frac{\kappa_*}{200~\text{cm}^2\,\text{g}^{-1}}\right)^{-1}
\left(\frac{n_0}{10^{8}~\text{cm}^{-3}}\right)^{-1},
\end{align}
where $\kappa_*$ is the mean dust opacity over the stellar spectrum. For the
envelopes considered here, this radius is far smaller than $R_{\text{in}}$, so
direct radiation does not reach the streamer. Direct radiation that escapes
along outflow cavities \citep[e.g., the flashlight effect;][]{Yorke2002,
Krumholz2009} is a three-dimensional effect outside our model.

The streamer is therefore subject only to the reprocessed infrared field, which
dominates the bolometric luminosity of protostars of all masses
\citep{Dunham2014,Motte2025}. In a steady state and under spherical symmetry,
energy conservation fixes the net flux of this field at every radius,
\begin{equation}
    \label{eq:flux}
    F(r) = \frac{L_*}{4\pi r^2} ,
\end{equation}
independently of the optical depth. We write the resulting force, relative to
the gravity of the star, as
\begin{equation}
\label{eq:gamma}
\Gamma(r) = \Gamma_0\,\eta(r), \qquad
\Gamma_0 = \frac{\kappa\, L_*}{4\pi c\,G M_*}, \qquad \eta(R_{\text{in}}) = 1.
\end{equation}
Numerically,
\begin{equation}
\label{eq:gamma_scaling}
\Gamma_0 = 7.7\times10^{-5}
\left(\frac{\kappa}{\text{cm}^2\,\text{g}^{-1}}\right)
\left(\frac{L_*}{L_{\odot}}\right)
\left(\frac{M_{\odot}}{M_*}\right).
\end{equation}
Here $\kappa$ is the flux-weighted mean opacity over the infrared spectrum. It
tends to the Rosseland mean where the envelope is optically thick to this
radiation and to the Planck mean where it is thin \citep{OssenkopfHenning1994,
Semenov2003}. For the opacity adopted below, the high-mass envelope has an
infrared optical depth of about ten from $R_{\text{in}}$ outward and of order
unity from $2000$~au, so it lies between the two limits.

The function $\eta(r)$ allows for a radial dependence of the opacity. If
$\kappa \propto T^{\beta}$ with $T \propto r^{-q}$, the force varies as $r^{-s}$
with $s = q\beta$. We adopt
\begin{equation}
\label{eq:eta}
\eta(r) = \min\!\left[1,\ \left(\frac{r}{R_{\text{in}}}\right)^{-s}\right],
\qquad s \ge 0,
\end{equation}
which is flat inside the core and corresponds to a gray opacity for $s = 0$ and
to a temperature-dependent opacity for $s \sim 1$. If the streamer is optically
thick to the reprocessed field, that is $\kappa\Sigma_s \gtrsim 1$ with
$\Sigma_s$ the column of the streamer across its width
(Equation~\ref{eq:alpha_def}), the force per unit mass is lower by a factor of
order $(\kappa\Sigma_s)^{-1}$, which we absorb into $\Gamma_0$.

\subsubsection{Hydrodynamic drag}
\label{subsec:drag_model}

Moving relative to the envelope, the parcel experiences a ram-pressure force
\begin{equation}
    \label{eq:f_drag}
    \vec{F}_{\text{drag}} = -\tfrac{1}{2}\,C_D\,A\,\rho(r)\,|\vec{v}|\,\vec{v},
\end{equation}
with $A$ the effective cross-section presented to the flow and $C_D$ the
dimensionless drag coefficient. For a blunt body in supersonic flow, $C_D$ is of
order unity \citep{KleinMcKeeColella1994}, and we take $C_D = 1$ in the
estimates below. Dividing by the parcel mass $m_s$, the acceleration is
\begin{equation}
    \label{eq:a_drag}
    \vec{a}_{\text{drag}} = -\alpha\,\frac{\rho(r)}{\Sigma_s}\,|\vec{v}| \vec{v},
\end{equation}
where the streamer column and the dimensionless efficiency are
\begin{equation}
    \label{eq:alpha_def}
    \Sigma_s \equiv R_s \rho_s, \qquad
    \alpha \equiv \tfrac{1}{2}\,C_D\,\frac{A}{m_s}\,\Sigma_s,
\end{equation}
with $R_s$ and $\rho_s$ the transverse size and density of the streamer. The
parcel enters $\alpha$ only through the combination $A\Sigma_s/m_s$, which
depends on its shape but not on its size or density. The column $\Sigma_s$ is
what the streamer carries through its own width and is measurable. Numerically,
\begin{equation}
    \label{eq:sigma_s}
    \Sigma_s = 3.5\times10^{-2}~\text{g\,cm}^{-2}
    \left(\frac{R_s}{500~\text{au}}\right)
    \left(\frac{n_s}{10^{6}~\text{cm}^{-3}}\right).
\end{equation}

The dimensionless efficiency $\alpha$ is fixed by how the streamer presents
itself to the flow. If it responds as a body, sweeping up ambient gas over its
full frontal area, then $\alpha = 3C_D/8 \simeq 0.4$ for a sphere, the case
familiar from studies of clouds overrun by a wind \citep{KleinMcKeeColella1994}.
If it is elongated and moves along its own axis, only its leading tip meets
undisturbed gas while the body follows through the channel already opened, and
$\alpha \simeq \tfrac{1}{2}C_D R_s/L$ for a length $L$. This gives
$\alpha \simeq 0.03$ for $R_s/L = 0.05$, for example a radius of $500$~au and a
length of $10^4$~au, and $\alpha = 5\times10^{-3}$ for $R_s/L = 0.01$, which we
take as an extreme lower bound. If instead it responds at its surface,
exchanging momentum with the surroundings through a turbulent mixing layer
rather than by displacing them, then $\alpha = 2\epsilon$ with $\epsilon$ an
entrainment efficiency of order $0.1$, suppressed by roughly an order of
magnitude at the high Mach numbers relevant here \citep{ScannapiecoBruggen2015},
so that $\alpha \simeq 0.02$ to $0.2$. Plausible values therefore span
$\alpha \sim 5\times10^{-3}$ to $0.4$, and we carry $\alpha$ as a free
parameter.

The effect of Equation~\eqref{eq:a_drag} is most directly seen in the angular
momentum. Gravity and radiation are central and exert no torque about the
origin, so drag alone changes $\vec{h} = \vec{r}\times\vec{v}$. Taking the cross
product of $\vec{r}$ with Equation~\eqref{eq:a_drag}, and using that
$\vec{a}_{\text{drag}}$ is antiparallel to $\vec{v}$,
\begin{equation}
    \label{eq:dh_dt}
    \dv{\vec{h}}{t} = \vec{r} \times \vec{a}_{\text{drag}}
    = -\frac{\alpha\,\rho(r)\,|\vec{v}|}{\Sigma_s}\,\vec{h} .
\end{equation}
The direction of $\vec{h}$ is unchanged, so the motion remains planar even with
drag acting, and the magnitude obeys
$\dd \ln h = -\alpha\rho\,|\vec{v}|\,\dd t/\Sigma_s$. Changing the independent
variable from time to path length with $\dd l = |\vec{v}|\,\dd t$ and
integrating gives
\begin{equation}
    \label{eq:dh_exact}
    \frac{h}{h_0} = \exp\!\left(-\alpha\,
    \frac{\Sigma_{\text{swept}}}{\Sigma_s}\right),
    \qquad \Sigma_{\text{swept}} = \int \rho\,\dd l,
\end{equation}
where $\Sigma_{\text{swept}}$ is the envelope column swept along the trajectory.
Equation~\eqref{eq:dh_exact} is exact and holds regardless of the other forces,
because they exert no torque. The attenuation is purely geometric: drag matters
once the swept column approaches the column that the streamer carries, and the
controlling quantity is the single combination
$\alpha\,\Sigma_{\text{swept}}/\Sigma_s$.

\subsection{Planar motion and scale-free form}
\label{subsec:scaling}

Since the direction of $\vec{h}$ is invariant (Equation~\ref{eq:dh_dt}), the
trajectory remains in the plane fixed by the initial conditions, and the
orientation enters only when projecting onto the sky.

Adopting $R_{\text{env}}$ as the unit of length and $M_{\text{tot}}$ as the unit
of mass fixes
\begin{equation}
    \label{eq:units}
    v_0 = \sqrt{\frac{G M_{\text{tot}}}{R_{\text{env}}}}, \qquad
    t_0 = \frac{R_{\text{env}}}{v_0},
\end{equation}
and we write $\tilde{\vec{r}} = \vec{r}/R_{\text{env}}$,
$\tilde{\vec{v}} = \vec{v}/v_0$, and $\tilde{t} = t/t_0$ for the scaled
position, velocity, and time. Equation~\eqref{eq:eom} then becomes
\begin{equation}
    \label{eq:eom_dimensionless}
    \dv[2]{\tilde{\vec{r}}}{\tilde{t}} =
    -\frac{f_*\left[1-\Gamma(\tilde{r})\right] + (1-f_*)\,\tilde{m}(\tilde{r})}
          {\tilde{r}^3}\,\tilde{\vec{r}}
    \;-\; D\,\tilde{\rho}(\tilde{r})\,|\tilde{\vec{v}}|\tilde{\vec{v}},
\end{equation}
with $\tilde{m} = M/M_{\text{env}}$, $\tilde{\rho} = \rho/\rho_0$, and
\begin{equation}
    \label{eq:dimensionless}
    f_* \equiv \frac{M_*}{M_{\text{tot}}}, \qquad
    \varepsilon \equiv \frac{R_{\text{in}}}{R_{\text{env}}}, \qquad
    D \equiv \frac{\alpha\,\rho_0 R_{\text{env}}}{\Sigma_s}.
\end{equation}
The ratio $\varepsilon$ does not appear explicitly in
Equation~\eqref{eq:eom_dimensionless}. It enters through $\tilde{m}$,
$\tilde{\rho}$, and $\Gamma$, which depend on the radius through
$x = r/R_{\text{in}} = \tilde{r}/\varepsilon$ in Equations~\eqref{eq:density},
\eqref{eq:menc}, and~\eqref{eq:eta}. The trajectory, therefore, depends on the
six dimensionless parameters $\{f_*, \varepsilon, p, \Gamma_0, s, D\}$ together
with the dimensionless launch conditions.

Both $f_*$ and $\Gamma_0$ involve $M_*$, but the equation of motion contains
only their product, $f_*\Gamma_0 = \kappa L_*/4\pi c\,G M_{\text{tot}}$, which
does not depend on $M_*$. The two are therefore independent inputs. Absolute
masses and radii do not enter the dynamics; they enter only through the
conversion factors
\begin{align}
    v_0 &= 2.98~\text{km\,s}^{-1}
    \left(\frac{M_{\text{tot}}}{100\,M_{\odot}}\right)^{1/2}
    \left(\frac{10^4~\text{au}}{R_{\text{env}}}\right)^{1/2}, \label{eq:v0}\\[4pt]
    t_0 &= 1.59\times10^{4}~\text{yr}
    \left(\frac{M_{\text{tot}}}{100\,M_{\odot}}\right)^{-1/2}
    \left(\frac{R_{\text{env}}}{10^4~\text{au}}\right)^{3/2}. \label{eq:t0}
\end{align}

In the drag-free limit, both $h$ and the specific energy
$E = \tfrac{1}{2}v^2 + \Phi(r)$ are conserved, where the potential $\Phi$
satisfies $\dd\Phi/\dd r = G\left[M_*(1-\Gamma) + M(r)\right]/r^2$ and is
elementary for the broken power law of Equation~\eqref{eq:density}; we give it
in closed form in Appendix~\ref{app:potential}. The radial turning points then
follow from
\begin{equation}
    \label{eq:turning}
    E = \Phi(r) + \frac{h^2}{2\,r^2},
\end{equation}
so pericenter and apocenter can be obtained by root finding, bypassing a full
trajectory integration when that is not required.

\subsection{Numerical implementation}
\label{subsec:numerics}

We integrate Equation~\eqref{eq:eom_dimensionless} in Cartesian coordinates,
with dimensions recovered through the unit scalings of
Equation~\eqref{eq:units}, so that lengths, times and masses are expressed in
au, yr and $M_{\odot}$, for which $G = 4\pi^2$. The integration uses an explicit
adaptive Runge-Kutta scheme of order 8
\citep[DOP853;][]{HairerNorsettWanner1993} as implemented in \textsc{SciPy}
\citep{Virtanen2020}, with relative and absolute tolerances of $10^{-11}$ and
$10^{-9}$. Every trajectory in a given figure is integrated to the same maximum
time; the first pericenter is located as a non-terminal event where $\dot{r}$
changes sign, and all quoted quantities are evaluated there.

Setting $M(r) = \Gamma = D = 0$ reproduces the analytic Kepler orbit to a
fractional error below $10^{-9}$. In the drag-free limit, the specific energy
and angular momentum are conserved to better than one part in $10^{9}$, and the
pericenter distances recovered from the integrated trajectories agree with the
roots of Equation~\eqref{eq:turning} to within the integration tolerance.

The model is implemented in \textsc{bstream}, a public Python code. Given the 
parameters of the envelope, the radiation term, and the drag term, together with 
the launch conditions, it returns the trajectory in the orbital plane and its 
projection on the plane of the sky, with the line-of-sight velocity, for 
comparison with observations. Radiation pressure and drag are optional, and 
without them the code integrates the ballistic case. All the results and figures 
of this paper were obtained with it.

\section{Analysis}
\label{sec:analysis}

We now examine the model, taking each parameter of
Equation~\eqref{eq:eom_dimensionless} in turn. Everything in this section is
dimensionless: lengths in units of $R_{\text{env}}$, speeds in units of $v_0$,
and times in units of $t_0$. No astrophysical values are adopted; those are
chosen in Section~\ref{sec:params}.

Several of the parameters act differently depending on how deeply the trajectory
penetrates. We therefore use two trajectories, released at the same scaled
radius $\tilde{r}_0 = 1.2$ with the same radial velocity and differing only in
angular momentum:
\begin{equation}
    \label{eq:launches}
    \tilde{h} = 0.4 \;\;\text{(wide)}, \qquad
    \tilde{h} = 0.1 \;\;\text{(deep)},
\end{equation}
both with $\tilde{v}_r = -0.3$. Unless stated otherwise, the remaining
parameters are $f_* = 0.2$, $p = 1.5$, $\varepsilon = 0.05$, $\Gamma_0 = 0$, and
$D = 0$, and one parameter is varied at a time. Both launches are
gravitationally bound in this reference configuration.

\begin{figure}[htbp]
    \centering
    \includegraphics[width=\columnwidth]{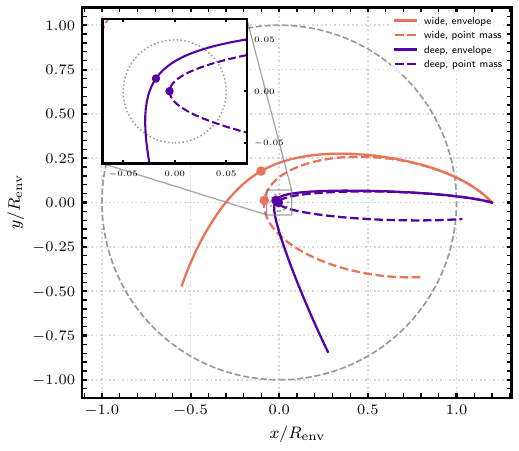}
    \caption{Orbital-plane trajectories of the two reference launches, wide
    ($\tilde{h} = 0.4$) and deep ($\tilde{h} = 0.1$), integrated through the
    reference envelope (solid; $f_* = 0.2$, $p = 1.5$, $\varepsilon = 0.05$) and
    with the same total mass placed at the origin (dashed). Pericenters are
    marked, and $R_{\text{in}}$ and $R_{\text{env}}$ are indicated. The inset
    enlarges the region around the core. With the envelope, each trajectory
    turns further out than its point-mass counterpart.}
    \label{fig:reference}
\end{figure}

Figure~\ref{fig:reference} shows the two launches in this reference
configuration, which carries neither radiation nor drag, together with the
corresponding point-mass orbits, obtained by placing the same total mass at the
origin. With the envelope, the two launches have pericenters
$\tilde{r}_{\text{peri}} = 0.205$ and $0.022$ in units of $R_{\text{env}}$. The
point-mass orbits have pericenters $0.085$ and $0.005$. The distributed envelope
therefore moves the turning point outward by a factor of $2.4$ in the first case
and $4.4$ in the second. At $\varepsilon = 0.05$ the two launches fall on
opposite sides of the core boundary: the first turns outside $R_{\text{in}}$ and
the second inside it, at $4.1\,R_{\text{in}}$ and $0.44\,R_{\text{in}}$
respectively.

\subsection{Pericenter as a diagnostic}
\label{subsec:pericenter}

A parcel with nonzero angular momentum does not spiral inward. Without drag, $h$
is exactly conserved, so the parcel cannot reach the star; it falls to a closest
approach and turns around. We refer throughout to the part of the trajectory
before that turning point as the inbound branch and to the part after it as the
outbound branch. We use that pericenter and the speed there as a summary of how
each ingredient reshapes the trajectory. The two are not independent: at the
turning point $\dot{r} = 0$, so
\begin{equation}
    \label{eq:vperi}
    \tilde{v}_{\text{peri}} = \tilde{h}/\tilde{r}_{\text{peri}}~,
\end{equation}
and in the drag-free sweeps below $\tilde{v}_{\text{peri}}$ provides no
information beyond the pericenter itself. Drag is the only ingredient that
breaks Equation~\eqref{eq:vperi}, because it removes angular momentum. With
drag, we quote the angular momentum lost instead of a change in speed.

\subsection{Envelope structure and the core radius}
\label{subsec:structure}

\begin{figure}[htbp]
    \centering
    \includegraphics[width=\columnwidth]{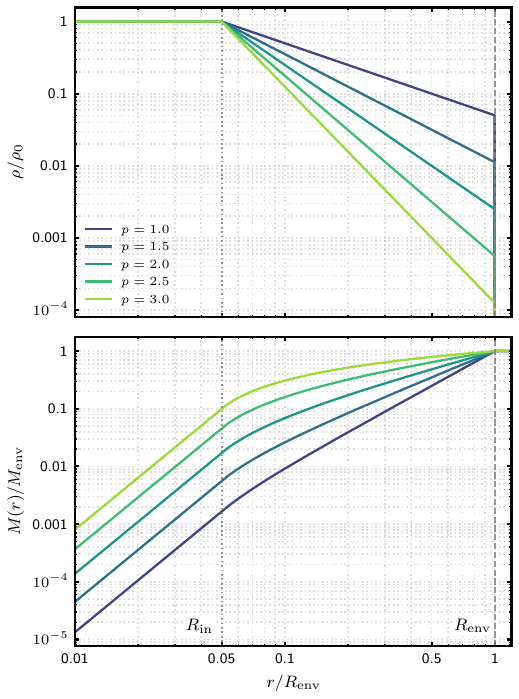}
    \caption{Envelope structure for five density indices at fixed
    $\varepsilon = 0.05$. \textbf{Top:} density normalized to the core value.
    \textbf{Bottom:} enclosed envelope mass in units of $M_{\text{env}}$. All
    models carry the same total envelope mass and converge at $R_{\text{env}}$;
    steeper profiles require a higher core density and place a larger fraction
    of the mass inside $R_{\text{in}}$. The core radius and the outer boundary
    are marked.}
    \label{fig:structure}
\end{figure}

The index $p$ does not change how much mass the envelope contains, only how it
is distributed. All models are normalized through Equation~\eqref{eq:rho_0} to
the same $M_{\text{env}}$ at $R_{\text{env}}$, so they are indistinguishable
from outside the envelope. Holding $M_{\text{env}}$ fixed while steepening the
profile forces higher $\rho_0$. Over $p = 1$ to $3$, the core density rises by a
factor of $60$, and the fraction of the envelope mass held within
$R_{\text{in}}$ rises from $0.2$ to $10$ percent (Figure~\ref{fig:structure}).

The core-radius ratio $\varepsilon$ is the weakest parameter. Where the
trajectory turns well outside the core, the mass-growth factor in
Equation~\eqref{eq:menc} is in its asymptotic regime and $R_{\text{in}}$
cancels,
\begin{equation}
    \label{eq:m_asymptotic}
    M(r) \;\longrightarrow\; M_{\text{env}}
    \left(\frac{r}{R_{\text{env}}}\right)^{3-p},
    \qquad R_{\text{in}} \ll r \le R_{\text{env}} .
\end{equation}
Varying $\varepsilon$ from $0.02$ to $0.10$, a factor of five that changes
$\rho_0$ by an order of magnitude, moves the wide pericenter by only $1.3$
percent and the deep pericenter by $2.3$ percent. Even the deep trajectory,
which turns inside the core, is insensitive because it responds to the enclosed
mass, and the core contains less than one percent of the envelope mass at
$p = 1.5$. For dynamical purposes, the envelope is therefore specified by
$(M_{\text{env}}, R_{\text{env}}, p)$ alone, all of which can be estimated from
observations. The core radius re-enters only through $\rho_0$, and so through
the drag parameter $D$ and the radiation profile of
Section~\ref{subsec:radiation}.

\subsection{Mass distribution}
\label{subsec:massdist}

Steeper profiles place more mass interior to the parcel at every radius,
strengthening the inward pull; a larger stellar mass fraction concentrates the
same total mass at the origin and does the same. Both drive the pericenter
inward and raise the pericenter speed, and the point-mass limit is recovered as
$f_* \to 1$.

\begin{figure*}[htbp]
    \centering
    \includegraphics[width=\textwidth]{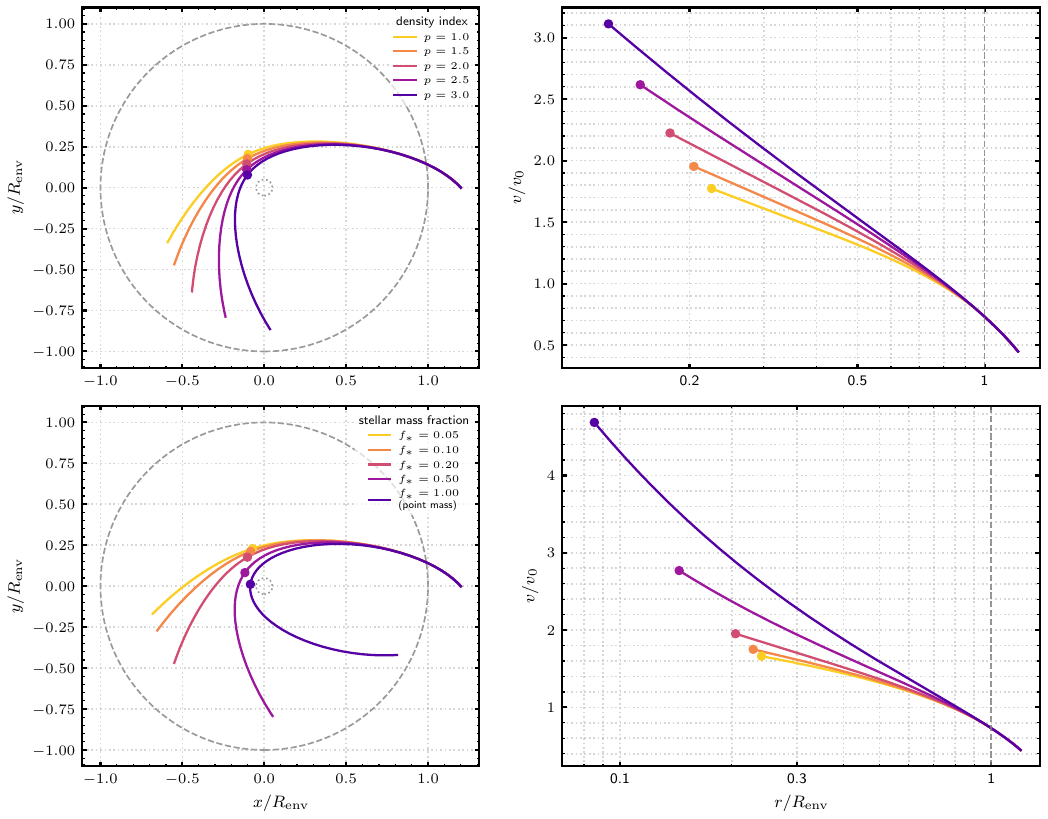}
    \caption{Dependence of the trajectory on the mass distribution, for the wide
    launch ($\tilde{h} = 0.4$, the larger angular momentum of the two).
    \textbf{Top row:} density index varied at $f_* = 0.2$. \textbf{Bottom row:}
    stellar mass fraction varied at $p = 1.5$, with $f_* = 1$ the point-mass
    limit. \textbf{Left:} orbital-plane trajectories, with pericenters marked
    and $R_{\text{in}}$ and $R_{\text{env}}$ indicated, the core radius ratio
    being $\varepsilon = 0.05$ throughout. \textbf{Right:} speed against radius
    along the inbound branch, which the outbound branch retraces exactly in the
    absence of drag. All curves coincide outside $R_{\text{env}}$, where the
    enclosed mass is the same in every model.}
    \label{fig:mass}
\end{figure*}

Figure~\ref{fig:mass} shows the two sweeps for the wide launch, and
Table~\ref{tab:mass} lists the values. The top row varies $p$ at fixed $f_*$,
and the bottom row varies $f_*$ at fixed $p$. In the left panels, all
trajectories coincide outside $R_{\text{env}}$, where the enclosed mass is the
same, and separate once inside the envelope. The more concentrated the mass, the
more the path bends toward the center and the closer the pericenter. The right
panels show the speed along the inbound branch. The curves again coincide
outside $R_{\text{env}}$ and then diverge, with the more concentrated models
reaching higher speeds at smaller radii. Each curve turns back at its
pericenter, since without drag the outbound branch retraces the inbound one, and
these turning points follow Equation~\eqref{eq:vperi}, because all the models
share the same angular momentum.

\begin{deluxetable}{ccccccc}
\tablecaption{Dependence of the trajectory on the mass distribution, for the
wide launch. \label{tab:mass}}
\tablehead{
\colhead{$p$} & \colhead{$\tilde{r}_{\text{peri}}$} &
\colhead{$\tilde{v}_{\text{peri}}$} & \colhead{\hspace{2em}} &
\colhead{$f_*$} &
\colhead{$\tilde{r}_{\text{peri}}$} & \colhead{$\tilde{v}_{\text{peri}}$}
}
\startdata
1.0 & 0.226 & 1.77 & & 0.05 & 0.241 & 1.66 \\
1.5 & 0.205 & 1.95 & & 0.10 & 0.229 & 1.75 \\
2.0 & 0.180 & 2.22 & & 0.20 & 0.205 & 1.95 \\
2.5 & 0.153 & 2.62 & & 0.50 & 0.144 & 2.77 \\
3.0 & 0.129 & 3.11 & & 1.00 & 0.085 & 4.69 \\
\enddata
\tablecomments{Left block: $p$ varied at $f_* = 0.2$. Right block: $f_*$ varied
at $p = 1.5$, the last entry being the point-mass limit.}
\end{deluxetable}

Over the surveyed ranges, the pericenter varies by a factor of $1.7$ with $p$
and $2.8$ with $f_*$, and the two act in the same direction. By
Equation~\eqref{eq:vperi} the pericenter speed varies by the same factors
inversely.

\subsection{Radiation pressure}
\label{subsec:radiation}

As in Section~\ref{subsec:grav_rad}, radiation reduces the stellar term alone,
and we restrict the Eddington factor to $\Gamma_0 \le 1$. A super-Eddington
source, for which the radiative force on dusty gas exceeds the stellar gravity,
would repel the parcel close to the star. The equations of motion remain valid
in that regime, but we do not explore it here.

Whether a trajectory is bound is fixed by its energy at launch. Released outside
the envelope with the stellar term fully offset, that is $\Gamma_0 = 1$ and
$s = 0$, the parcel is bound only if $\tilde{v}_0^2/2 < (1-f_*)/\tilde{r}_0$,
which for the launches of Equation~\eqref{eq:launches} requires
$f_* \lesssim 0.88$. Since $f_* = 0.2$ is fixed here, all the models in this
section are bound. In a system dominated by its protostar they would not be, and
the material would escape after passing pericenter unless it were intercepted by
the disk or otherwise disrupted on the way in.

The magnitude of the effect of radiation pressure on a given trajectory is set
by two factors: the envelope mass interior to the turning point, which radiation
does not offset, and the radial profile $\eta(r)$ of the radiative term.

\begin{figure*}[htbp]
    \centering
    \includegraphics[width=\textwidth]{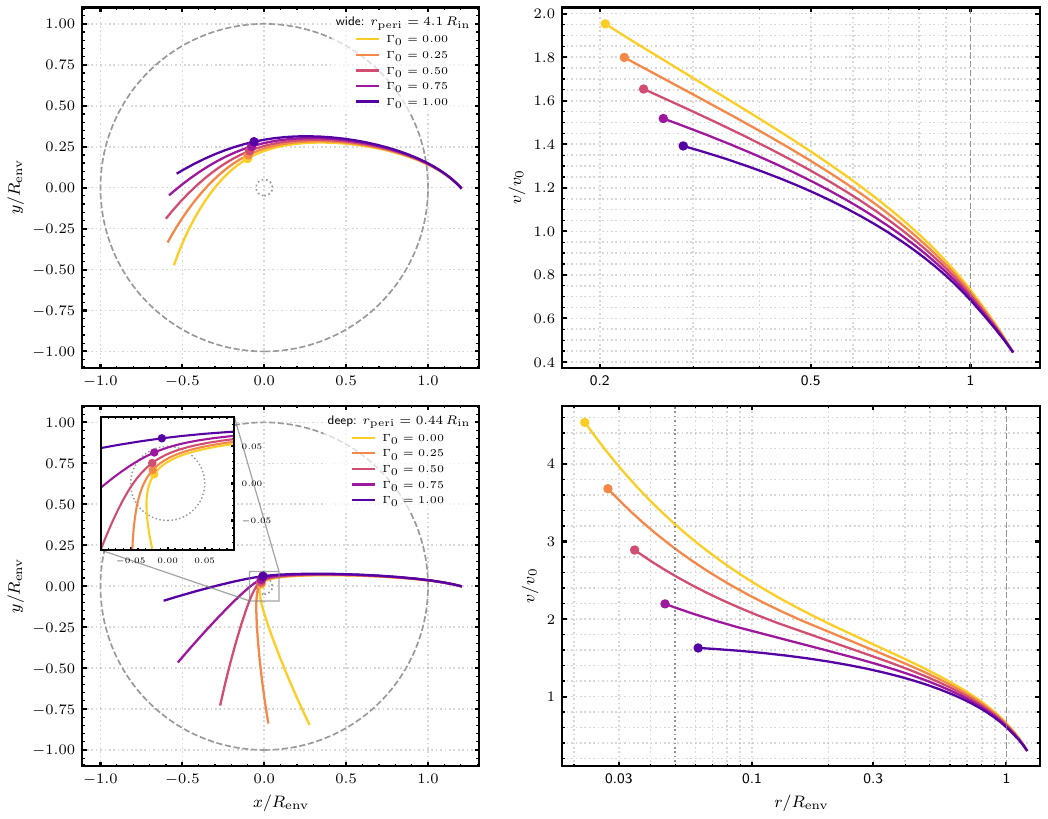}
    \caption{Radiation pressure for varying Eddington factor at $s = 0$, so that
    $\Gamma(r) = \Gamma_0$. \textbf{Top row:} the wide launch,
    $\tilde{h} = 0.4$. \textbf{Bottom row:} the deep launch, $\tilde{h} = 0.1$,
    whose pericenter region is shown enlarged in the inset. \textbf{Left:}
    orbital-plane trajectories, with pericenters marked. \textbf{Right:} speed
    against radius along the inbound branch. The deep trajectory is displaced by
    a much larger factor, because it turns where the envelope has contributed
    almost no enclosed mass and the stellar term, which radiation reduces,
    dominates.}
    \label{fig:gamma}
\end{figure*}

Figure~\ref{fig:gamma} takes the first of these, sweeping $\Gamma_0$ at $s = 0$
so that $\Gamma(r) = \Gamma_0$. Both launches widen monotonically, but by very
different amounts: at $\Gamma_0 = 1$ the wide pericenter grows by $40$ percent
and the deep one by $179$ percent. The reason is the mass already enclosed. At
the wide pericenter the envelope has contributed $0.070\,M_{\text{tot}}$ against
a stellar $f_* = 0.2$, so a substantial term unaffected by radiation always
remains; at the deep pericenter it has contributed only
$4\times10^{-4}\,M_{\text{tot}}$, so the parcel turns in what is effectively a
point-mass potential and offsetting the stellar gravity removes almost all of
the attraction.

The sweep also crosses a qualitative boundary. Beyond $\Gamma_0 \simeq 0.9$ the
deep pericenter moves outside $R_{\text{in}}$, reaching $1.23\,R_{\text{in}}$ at
$\Gamma_0 = 1$: strong radiation converts a core-penetrating trajectory into one
that no longer enters the core.

The second dependence is the radial profile $\eta$ itself, and it is
subdominant. Recalling Equations~\eqref{eq:gamma} and~\eqref{eq:eta}, the
Eddington factor is $\Gamma(r) = \Gamma_0\,\eta(r)$ with
$\eta = \min[1, (r/R_{\text{in}})^{-s}]$ and $\eta(R_{\text{in}}) = 1$, so
$\Gamma_0$ sets the scale of the radiative term and $s$ governs how quickly it
falls off outside the core. Since $\eta$ decreases outward and saturates within
$R_{\text{in}}$, increasing $s$ weakens the force over most of the trajectory
for the two launches.

The lower block of Table~\ref{tab:radiation} gives the effect at
$\Gamma_0 = 0.5$, with the shift quoted against both the ballistic case
($\Gamma_0 = 0$) and the $s = 0$ model. Read against $s = 0$, raising $s$ from
$0$ to $2$ reduces the pericenter by $15.0$ percent for the wide launch and
$16.6$ percent for the deep one, so the sensitivity to $s$ itself is comparable
for both launches.

What differs is the residual effect of radiation once $s$ is large. Measured
against the ballistic case, the wide launch is displaced by $18$ percent at
$s = 0$ but by only $0.4$ percent at $s = 2$, whereas the deep launch retains a
$31$ percent displacement out of an initial $57$. A trajectory that turns well
outside $R_{\text{in}}$ therefore carries a radiative signature only when $\eta$
is close to flat, while one that penetrates the core carries a substantial
signature for any $s$, because $\eta$ saturates over the region around
pericenter. Constraining the pair $(\Gamma_0, s)$ jointly thus requires a
streamer that approaches the core; a wide one constrains only an effective
$\Gamma$ averaged over the radii it samples.

\begin{deluxetable*}{cccccccc}
\tablecaption{Effect of the radiation parameters for the two launches. The top
block varies the Eddington factor at $s = 0$, and the lower block the radial
index at fixed $\Gamma_0 = 0.5$. \label{tab:radiation}}
\tablehead{
\colhead{} & \multicolumn{3}{c}{wide} & \colhead{\hspace{1.5em}} &
\multicolumn{3}{c}{deep} \\
\colhead{} & \colhead{$\tilde{r}_{\text{peri}}$} &
\colhead{vs.\ ballistic} & \colhead{vs.\ $s = 0$} & \colhead{} &
\colhead{$\tilde{r}_{\text{peri}}$} &
\colhead{vs.\ ballistic} & \colhead{vs.\ $s = 0$}
}
\startdata
\cutinhead{$\Gamma_0$ at $s = 0$}
0.00 & 0.205 & \nodata & \nodata & & 0.022 & \nodata & \nodata \\
0.25 & 0.222 & $+8.6\%$  & \nodata & & 0.027 & $+23.2\%$  & \nodata \\
0.50 & 0.242 & $+18.1\%$ & \nodata & & 0.035 & $+57.0\%$  & \nodata \\
0.75 & 0.264 & $+28.6\%$ & \nodata & & 0.046 & $+106.6\%$ & \nodata \\
1.00 & 0.287 & $+40.3\%$ & \nodata & & 0.062 & $+178.8\%$ & \nodata \\
\cutinhead{$s$ at $\Gamma_0 = 0.5$}
0.0 & 0.242 & $+18.1\%$ & \nodata  & & 0.035 & $+57.0\%$ & \nodata \\
0.5 & 0.217 & $+6.1\%$  & $-10.2\%$ & & 0.031 & $+42.5\%$ & $-9.2\%$ \\
1.0 & 0.210 & $+2.3\%$  & $-13.4\%$ & & 0.030 & $+36.3\%$ & $-13.2\%$ \\
2.0 & 0.206 & $+0.4\%$  & $-15.0\%$ & & 0.029 & $+30.8\%$ & $-16.6\%$ \\
\enddata
\tablecomments{The ballistic reference is $\Gamma_0 = 0$, the first row of the
upper block. In that block the two references coincide, so the columns labeled
``vs.\ $s = 0$'' are given only for the lower one. The $\Gamma_0 = 0.5$, $s = 0$
entry appears in both blocks.}
\end{deluxetable*}

\subsection{Hydrodynamic drag}
\label{subsec:drag}

\begin{figure*}[htbp]
    \centering
    \includegraphics[width=\textwidth]{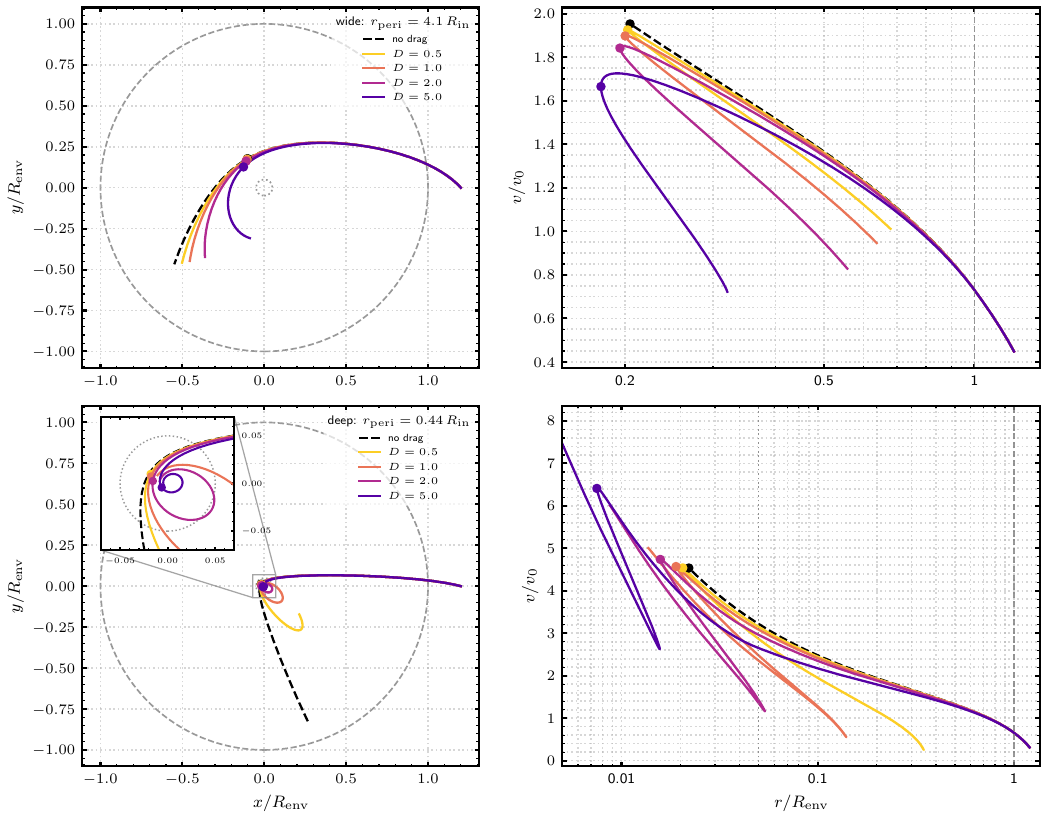}
    \caption{Effect of drag for varying $D$, with the drag-free case dashed.
    \textbf{Top row:} the wide launch, $\tilde{h} = 0.4$. \textbf{Bottom row:}
    the deep launch, $\tilde{h} = 0.1$, with its pericenter region shown
    enlarged in the inset. \textbf{Left:} orbital-plane trajectories, with
    pericenters marked. \textbf{Right:} speed against radius, showing both the
    inbound and the outbound branches. Without drag the two overlie exactly, a
    direct check of energy conservation; with drag they separate, and the gap
    between them is the energy lost during the passage.}
    \label{fig:drag}
\end{figure*}

Drag removes both energy and angular momentum, so it lowers the pericenter and
breaks Equation~\eqref{eq:vperi}. We therefore quote the fraction of the
specific angular momentum lost by pericenter, $\Delta h/h = 1 -
\tilde{r}_{\text{peri}}\tilde{v}_{\text{peri}}/\tilde{h}$. Figure~\ref{fig:drag}
and Table~\ref{tab:drag} show the response for both launches.

\begin{deluxetable}{cccccc}
\tablecaption{Effect of the drag parameter
$D = \alpha\rho_0 R_{\text{env}}/\Sigma_s$ for the two launches.
\label{tab:drag}}
\tablehead{
\colhead{} & \multicolumn{2}{c}{wide} & \colhead{\hspace{2em}} &
\multicolumn{2}{c}{deep} \\
\colhead{$D$} & \colhead{$\tilde{r}_{\text{peri}}$} &
\colhead{$\Delta h/h$} & \colhead{} &
\colhead{$\tilde{r}_{\text{peri}}$} & \colhead{$\Delta h/h$}
}
\startdata
0    & 0.205 & \nodata & & 0.022 & \nodata \\
0.5  & 0.203 & 2.5\%   & & 0.021 & 6.8\% \\
1.0  & 0.200 & 5.0\%   & & 0.019 & 13.3\% \\
2.0  & 0.196 & 10.0\%  & & 0.016 & 25.2\% \\
5.0  & 0.179 & 25.4\%  & & 0.008 & 52.0\% \\
\enddata
\tablecomments{$\Delta h/h = 1 - \tilde{r}_{\text{peri}}\tilde{v}_{\text{peri}}
/\tilde{h}$ is the fraction of the angular momentum lost by pericenter, and is
positive by construction. At $D \gtrsim 7$ for the wide launch the parcel loses
enough angular momentum on the first passage to spiral to the center rather than
turn.}
\end{deluxetable}

At the same drag parameter $D = \alpha\,\rho_0 R_{\text{env}}/\Sigma_s$ of
Equation~\eqref{eq:dimensionless}, the deep trajectory loses angular momentum
about two and a half times faster, because it crosses the dense core and sweeps
a larger column. In units of $\rho_0 R_{\text{env}}$, the swept column
$\Sigma_{\text{swept}}$ is $0.050$ for the wide launch and $0.140$ for the deep
one.

Equation~\eqref{eq:dh_exact} accounts for this. The angular momentum lost
depends on $\alpha\,\Sigma_{\text{swept}}/\Sigma_s$, which can be written in
terms of the drag parameter $D$ by multiplying and dividing by
$\rho_0 R_{\text{env}}$,
\begin{equation}
    \label{eq:D_column}
    \alpha\,\frac{\Sigma_{\text{swept}}}{\Sigma_s}
    = \frac{\alpha\,\rho_0 R_{\text{env}}}{\Sigma_s}\,
      \frac{\Sigma_{\text{swept}}}{\rho_0 R_{\text{env}}}
    = D\,\frac{\Sigma_{\text{swept}}}{\rho_0 R_{\text{env}}} .
\end{equation}
The controlling quantity is therefore $D$ multiplied by the swept column
expressed in units of $\rho_0 R_{\text{env}}$. The drag parameter alone
therefore does not fix the outcome. The distinction matters because $D$ is set
by the streamer and the envelope and is known before the trajectory is computed,
whereas $\Sigma_{\text{swept}}$ is a property of the path and is known only
afterwards.

\begin{figure}[htbp]
    \centering
    \includegraphics[width=\columnwidth]{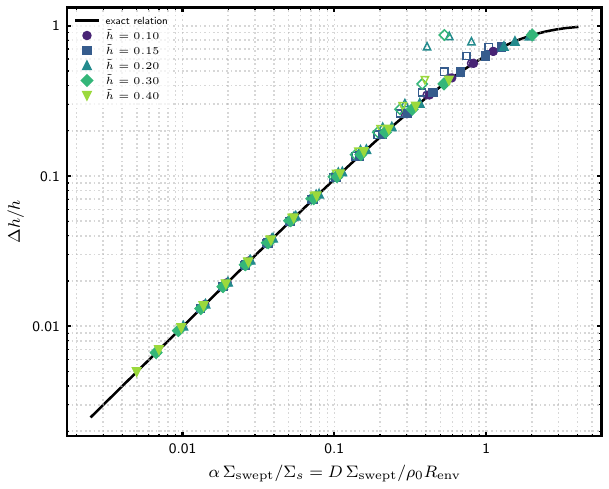}
    \caption{Angular momentum lost by pericenter, for five launches spanning
    $\tilde{h} = 0.1$ to $0.4$, each at fourteen values of $D$ between $0.1$ and
    $8$, against the single variable $x = \alpha\,\Sigma_{\text{swept}}/\Sigma_s
    = D\,\Sigma_{\text{swept}}/\rho_0 R_{\text{env}}$, the two forms being equal
    by Equation~\eqref{eq:D_column}. The solid line is
    Equation~\eqref{eq:dh_exact}, $\Delta h/h = 1 - e^{-x}$. Filled symbols
    evaluate $\Sigma_{\text{swept}}$ along the braked trajectory and follow it
    exactly; open symbols use the drag-free path, which can be estimated in
    advance. Each pair comes from the same trajectory and so shares an ordinate,
    the open symbol being displaced horizontally to the left because the braked
    path sweeps more material than the unperturbed one. The displacement is
    negligible while the loss is small and grows with it, leaving the open
    symbols progressively further above the curve.}
    \label{fig:collapse}
\end{figure}

Figure~\ref{fig:collapse} tests Equation~\eqref{eq:dh_exact} directly.
Integrating launches spanning $\tilde{h} = 0.1$ to $0.4$, each at fourteen
values of $D$ between $0.1$ and $8$, the filled symbols reproduce it to better
than $2\times10^{-3}$ in $\Delta h/h$, including cases that lose most of their
angular momentum.

Evaluating $\Sigma_{\text{swept}}$ on the drag-free path is accurate while the
loss is small, since drag then perturbs the trajectory only weakly, and gives
\begin{equation}
    \label{eq:dh_weak}
    \frac{\Delta h}{h} \simeq \alpha\,\frac{\Sigma_{\text{swept}}}{\Sigma_s} .
\end{equation}
This reproduces the integrated values to better than one percent while the loss
stays below about $10$ percent, and is shown by the open symbols in
Figure~\ref{fig:collapse}. Beyond that the two columns diverge: the braked
trajectory turns further in and sweeps more material than the unperturbed path,
by as much as a factor of three in the most strongly braked case shown. Once the
swept column becomes comparable to the column the streamer carries, the parcel
spirals inward instead of turning.

\subsection{Degeneracies}
\label{subsec:degeneracy}

Any two parameters that move the pericenter can be traded against one another at
fixed turning point, so a measured pericenter alone constrains only a
combination. We explore the main three of such pairs here. The envelope profile
$p$ and the stellar mass fraction $f_*$ both move the pericenter inward, so an
increase in one can be compensated by a decrease in the other. Radiation
$\Gamma_0$ moves it outward, and so can compensate an increase in either.
Solving for the pairs that give the reference pericenter
$\tilde{r}_{\text{peri}} = 0.205$ results in the values reported in
Table~\ref{tab:degeneracy}.

\begin{deluxetable*}{cccccccc}
\tablecaption{Parameter pairs that reproduce the reference pericenter
$\tilde{r}_{\text{peri}} = 0.205$, for the three degenerate families.
\label{tab:degeneracy}}
\tablehead{
\multicolumn{2}{c}{$f_*$ vs $p$} & \colhead{\hspace{1em}} &
\multicolumn{2}{c}{$p$ vs $\Gamma_0$} & \colhead{\hspace{1em}} &
\multicolumn{2}{c}{$f_*$ vs $\Gamma_0$} \\
\colhead{$p$} & \colhead{$f_*$} & \colhead{} &
\colhead{$p$} & \colhead{$\Gamma_0$} & \colhead{} &
\colhead{$f_*$} & \colhead{$\Gamma_0$}
}
\startdata
1.00 & 0.274 & & 1.50 & 0.000 & & 0.20 & 0.000 \\
1.25 & 0.243 & & 1.75 & 0.192 & & 0.30 & 0.231 \\
1.50 & 0.200 & & 2.00 & 0.422 & & 0.40 & 0.346 \\
1.75 & 0.141 & & 2.25 & 0.691 & & 0.50 & 0.415 \\
2.00 & 0.056 & & 2.50 & 0.993 & & 0.60 & 0.462 \\
\hline
\multicolumn{2}{c}{$\max|\Delta v|/v_0 = 0.03$} & &
\multicolumn{2}{c}{$0.07$} & &
\multicolumn{2}{c}{$0.16$} \\
\enddata
\tablecomments{The $f_*$ vs $p$ family terminates near $p = 2.1$, beyond which
even $f_* \to 0$ turns too far in; the $p$ vs $\Gamma_0$ family terminates near
$p = 2.5$, where $\Gamma_0$ reaches unity. The last row gives the largest
velocity difference along each family, relative to its own reference model, over
the inbound branch.}
\end{deluxetable*}

\begin{figure*}[htbp]
    \centering
    \includegraphics[width=\textwidth]{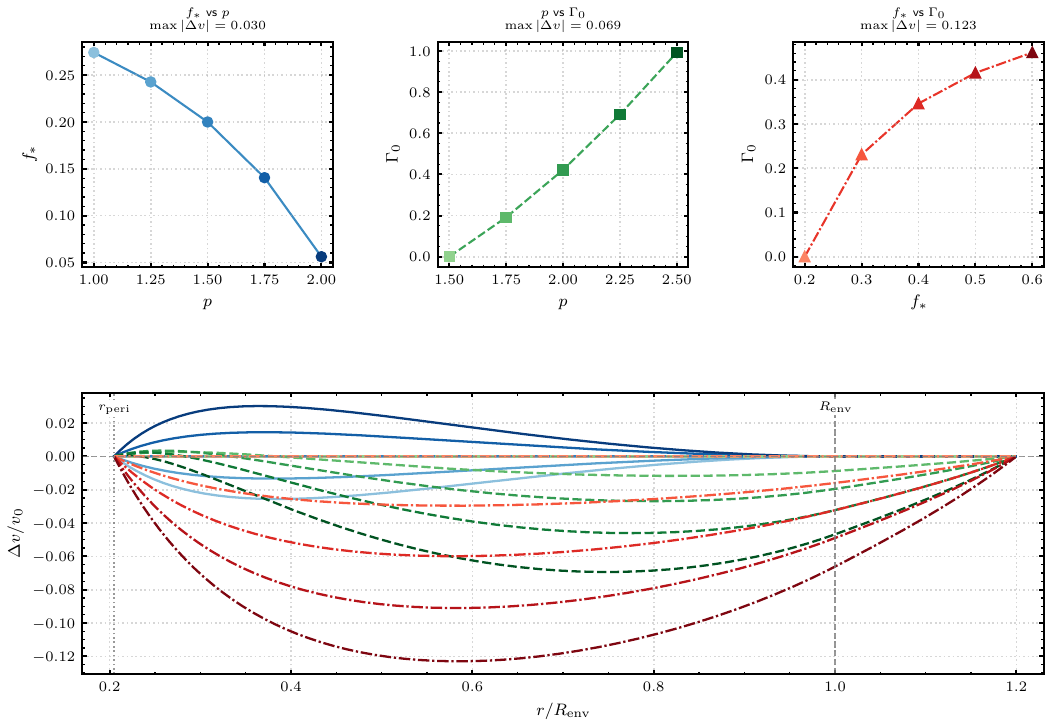}
    \caption{Three families of models sharing the reference pericenter
    $\tilde{r}_{\text{peri}} = 0.205$. \textbf{Top row:} the matched pairs for
    each family, one panel per pair, with the largest velocity deviation along
    it given above each panel. \textbf{Bottom:} the velocity residual along the
    inbound branch, each family relative to its own reference model, shaded from
    light to dark along the sequence and drawn with a distinct line style for
    each family. All three families converge at both ends of the range, at the
    launch radius $\tilde{r}_0$ because the initial conditions are shared, and
    at the pericenter because the match is imposed there and
    $\tilde{v}_{\text{peri}} = \tilde{h}/\tilde{r}_{\text{peri}}$ is therefore
    matched as well. In between, the $f_*$ against $p$ family remains at zero
    throughout $r > R_{\text{env}}$, since both of its parameters act solely on
    the enclosed mass, whereas the families involving $\Gamma_0$ separate at
    every radius.}
    \label{fig:degeneracy}
\end{figure*}

The three families are not equally degenerate. Comparing the velocity field
along each against its own reference model (Figure~\ref{fig:degeneracy}), the
largest deviation over the inbound branch is $0.03\,v_0$ for $f_*$ against $p$,
$0.07\,v_0$ for $p$ against $\Gamma_0$, and $0.16\,v_0$ for $f_*$ against
$\Gamma_0$, a range of a factor of five.

These differences follow from where each parameter acts. Both $f_*$ and $p$
shape the enclosed mass, and neither has any effect outside $R_{\text{env}}$, so
a matched pair reproduces the whole velocity field to within a few percent and
is identical outside the envelope. For $s = 0$, as adopted here, radiation acts
at every radius with the same strength, so any family involving $\Gamma_0$
separates at large radii, where the mass distribution has no effect. This limits
what a streamer can say about the protostellar mass. Obtaining $M_*$ requires
$f_*$, but a change in $f_*$ and a compensating change in $p$ give the same
pericenter, with velocities along the path that differ by a few percent at most.

Breaking the $f_*$--$p$ degeneracy therefore requires information beyond the
shape of the trajectory. Two routes are available. The members of the family
share the same total mass but they divide it differently: across
Table~\ref{tab:degeneracy}, the protostellar mass varies by a factor of $4.9$,
while the envelope mass varies by only $30$ percent. An independent measurement
of the protostellar mass therefore fixes $f_*$, and the pericenter then
determines $p$; a measurement of the envelope mass is easier to obtain but far
less discriminating, because the $30$ percent variation along the family is
smaller than the systematic uncertainty of masses derived from dust emission.

Alternatively, drag distinguishes them. The members share a pericenter but not a
density normalization: along the family of Table~\ref{tab:degeneracy}, the core
density $n_0$ varies by a factor of $13$, and the swept column
$\Sigma_{\text{swept}}$ varies by a factor of $1.9$. By
Equation~\eqref{eq:dh_exact}, a streamer of given $\Sigma_s$ is therefore braked
by different amounts in models that are otherwise indistinguishable.

Drag has been left out of the families above, and the reason is that it is not
degenerate with the other parameters in the same sense. Every drag-free
ingredient conserves $h$, so all of the matched models satisfy
$\tilde{v}_{\text{peri}} = \tilde{h}/\tilde{r}_{\text{peri}}$ and are
indistinguishable at the turning point. Drag alone breaks that relation, by
Equation~\eqref{eq:dh_dt}, so a braked model that reproduces the reference
pericenter does not reproduce the reference pericenter speed. Taking $p = 1$,
which turns too far out, and adding drag until the pericenter returns to
$\tilde{r}_{\text{peri}} = 0.205$ requires $D = 1.39$ and leaves
$\tilde{v}_{\text{peri}} = 1.62$ against $1.95$ for the drag-free reference, a
difference of $17$ percent. The pericenter and the pericenter speed together
therefore separate drag from the other ingredients, whereas they do not separate
the three pairs of Table~\ref{tab:degeneracy}.

\section{Application to observations}
\label{sec:params}

We now apply the model to two representative systems, a low-mass and a high-mass
protostar embedded in their envelopes. Table~\ref{tab:fiducial} lists the
adopted parameters and the dimensionless quantities derived from them.
Section~\ref{subsec:choice} gives the observational basis for these values.
Sections~\ref{subsec:mfit} to~\ref{subsec:app_drag} then present the mass
returned by a Keplerian fit, the effect of radiation, and the streamer column
required for drag to be negligible.

\begin{deluxetable}{lccc}
\tablecaption{The two representative systems. \label{tab:fiducial}}
\tablehead{
\colhead{Quantity} & \colhead{Symbol} & \colhead{Low mass} & \colhead{High mass}
}
\startdata
\cutinhead{Adopted}
Protostellar mass $[M_{\odot}]$      & $M_*$            & 0.3    & 20  \\
Envelope mass $[M_{\odot}]$          & $M_{\text{env}}$ & 3.0    & 100 \\
Bolometric luminosity $[L_{\odot}]$  & $L_*$            & 1      & $10^5$ \\
Core radius $[\mathrm{au}]$          & $R_{\text{in}}$  & 100    & 100 \\
Envelope radius $[10^3~\mathrm{au}]$ & $R_{\text{env}}$ & 5      & 10 \\
Density index                        & $p$              & 2.0    & 1.5 \\
\cutinhead{Derived}
Stellar mass fraction                & $f_*$            & 0.091  & 0.167 \\
Core radius ratio                    & $\varepsilon$    & 0.02   & 0.01 \\
Core number density $[\mathrm{cm^{-3}}]$ & $n_0$        & $6.1\times10^{8}$ & $1.5\times10^{9}$ \\
Eddington factor                     & $\Gamma_0$       & $1.3\times10^{-4}$ & 0.191              \\
Velocity unit $[\mathrm{km\,s^{-1}}]$ & $v_0$           & 0.77   & 3.26 \\
Time unit $[10^4~\mathrm{yr}]$       & $t_0$            & 3.10   & 1.45 \\
\cutinhead{Launch}
Position $[10^3~\mathrm{au}]$        & $\vec{r}_0$      & $(6,0,0)$  & $(12,0,0)$ \\
Velocity, wide $[\mathrm{km\,s^{-1}}]$ & $\vec{v}_0$    & $(-0.23,0.26,0)$ & $(-0.98,1.09,0)$ \\
Velocity, deep $[\mathrm{km\,s^{-1}}]$ & $\vec{v}_0$    & $(-0.23,0.06,0)$ & $(-0.98,0.27,0)$ \\
Scaled radius                        & $\tilde{r}_0$    & 1.2    & 1.2 \\
Scaled radial velocity               & $\tilde{v}_r$    & $-0.3$ & $-0.3$ \\
Scaled angular momentum, wide        & $\tilde{h}$      & 0.4    & 0.4 \\
Scaled angular momentum, deep        & $\tilde{h}$      & 0.1    & 0.1 \\
\enddata
\tablecomments{References for the selection of values are given in Section
\ref{subsec:choice}. $n_0$ assumes $\mu_{\ce{H2}} = 2.8$ and $\Gamma_0$ a mean
infrared dust opacity $\kappa = 0.5~\mathrm{cm^2\,g^{-1}}$. The two launches are
specified by the scaled quantities, which are the same for both systems and
match the wide and deep launches of Equation~\eqref{eq:launches}. The
dimensional values follow from $v_0$.}
\end{deluxetable}

\subsection{Observationally motivated parameters}
\label{subsec:choice}

The low-mass model parameters in Table~\ref{tab:fiducial} are mostly drawn from
the archetypal example of the accretion streamer in the Per-emb-2 protostellar
system \citep{Pineda2020,Taniguchi2024}. The protostellar and envelope
properties are consistent with those reported in \citet{Enoch2009} from
millimeter and infrared SED modeling, and in \citet{Yen2015} from resolved
molecular kinematics.

For the case of a high-mass protostar, the values of Table~\ref{tab:fiducial}
are chosen as follows. A protostellar mass $M_* = 20\,M_{\odot}$ is
representative of an object well within the high-mass regime
\citep[$M_*>8\,M_\odot$, for a review, see ][]{Beuther2025}. It corresponds to
an O8.5 type main-sequence star with a luminosity of
$L \approx 10^{4.82}\,L_{\odot}$ \citep{Martins2005}. Since protostellar objects
are still actively accreting, a roughly equal contribution of accretion
luminosity is considered \citep{Hosokawa2010,KuiperHosokawa2018}, and we
therefore use a total bolometric luminosity of $L_* = 10^5\,L_{\odot}$. The
envelope mass is chosen at $M_\mathrm{env} = 100\,M_{\odot}$, corresponding to a
deeply embedded protostar such as G328.25 \citep{Csengeri2018}. Envelopes around
high-mass protostars are ubiquitously massive, ranging from $\sim 10$ to
$10^3\,M_{\odot}$
\citep[e.g.,][]{Ilee2016,Csengeri2017,DeBuizer2017,Miyawaki2022}. The envelope
radius is set to $R_\mathrm{env} = 10^4$~au, corresponding to the inner part of
\textit{Herschel}-defined massive dense cores \citep[MDCs,][]{Motte2018}. The
density index $p = 1.5$ is consistent with the value assumed in the
turbulent-core model of \citet{McKeeTan2003} and is supported by modeling of
observed envelopes \citep{vanderTak2000}. \citet{Palau2014} found more sources
near $p\approx1.5$ than near $2$, while \citet{Gieser2021} recovered slopes
closer to $2$, although on smaller scales. Section~\ref{subsec:massdist} shows
how the trajectory responds to a change of $p$ within this range.

In principle, the core radius $R_{\text{in}}$ enters the model only as a device
to remove the divergence of a pure power law at the origin, and
Section~\ref{subsec:structure} shows that the trajectory is insensitive to it,
provided the parcel turns well outside. It is nonetheless natural to identify it
with the radius at which the envelope gives way to a disk. We adopt $100$~au for
both systems. For the low-mass case, it is at the upper end of the disk radii
found by the CAMPOS \citep{Hsieh2024} and FAUST \citep{Maureira2026} surveys. In
our low-mass model, changing $R_{\text{in}}$ to the median observed value of 40
au decreases $r_\mathrm{peri}$ and increases $M_\mathrm{fit}$ by $0.6$ percent
for the wide launch and by $2.6$ percent for the deep launch. For the high-mass
case, $100$~au matches the massive protostellar disks in the DIHCA survey
\citep{Olguin2026} and is consistent with the compilation of
\citet{BeltranDeWit2016}.

Two estimates fix the radiation term. First, by Equation~\eqref{eq:r_tau},
direct stellar radiation is absorbed within $0.12$ and $0.05$~au of the star in
the low- and high-mass systems. Both radii are far inside $R_{\text{in}}$, so
only the reprocessed field acts on the streamer. Second, the optical depth of
the streamer to that field is $\kappa\Sigma_s \lesssim 1$ for the observed
columns quoted in Section~\ref{subsec:app_drag}. We therefore apply no
self-shielding correction, and $\Gamma_0$ follows from the stellar properties
alone through Equation~\eqref{eq:gamma_scaling}. We adopt a gray opacity,
$s = 0$, which gives the largest effect for a given $\Gamma_0$.

With the previous considerations, we now evaluate the two models of
Table~\ref{tab:fiducial}, using the same two launches as in
Section~\ref{sec:analysis}, $\tilde{r}_0 = 1.2$ and $\tilde{v}_r = -0.3$ with
$\tilde{h} = 0.4$ (wide) or $\tilde{h} = 0.1$ (deep). The wide launch turns at
10 to 21 core radii. The deep launch turns at 1.4 to 2.5 core radii, close to
the disk. Note that the reference value in that section, $f_* = 0.2$, is about
twice that of the low-mass system and close to that of the high-mass one.

\subsection{The inferred mass}
\label{subsec:mfit}

Table~\ref{tab:results} collects the outcome for both systems and both launches.
In each case a Keplerian streamline that reproduces the computed pericenter from
the same launch conditions returns a central mass $M_{\text{fit}}$ that is
neither the protostellar mass nor the total.

\begin{deluxetable}{lcc}
\tablecaption{Trajectories for the two systems of Table~\ref{tab:fiducial}, in
the ballistic case. \label{tab:results}}
\tablehead{
\colhead{Quantity} & \colhead{Low mass} & \colhead{High mass}
}
\startdata
$M_*$ $[M_{\odot}]$                            & 0.30 & 20.0 \\
$M_{\text{tot}}$ $[M_{\odot}]$                 & 3.30 & 120  \\
\cutinhead{Wide launch ($\tilde{h} = 0.4$)}
$r_{\text{peri}}$ $[\mathrm{au}]$              & 977  & 2116 \\
$v_{\text{peri}}$ $[\mathrm{km\,s^{-1}}]$      & 1.57 & 6.17 \\
$t_{\text{peri}}$ $[10^4~\mathrm{yr}]$         & 4.11 & 1.96 \\
$\Sigma_{\text{swept}}$ $[\mathrm{g\,cm^{-2}}]$  & 0.71 & 4.56 \\
$M_{\text{fit}}$ $[M_{\odot}]$                 & 1.54 & 52.0 \\
$M_{\text{fit}}/M_*$                           & 5.12 & 2.60 \\
$M_{\text{fit}}/M_{\text{tot}}$                & 0.47 & 0.43 \\
point-mass $r_{\text{peri}}$ $[\mathrm{au}]$   & 427  & 853 \\
\cutinhead{Deep launch ($\tilde{h} = 0.1$)}
$r_{\text{peri}}$ $[\mathrm{au}]$              & 142  & 247 \\
$v_{\text{peri}}$ $[\mathrm{km\,s^{-1}}]$      & 2.69 & 13.2 \\
$t_{\text{peri}}$ $[10^4~\mathrm{yr}]$         & 3.79 & 1.81 \\
$\Sigma_{\text{swept}}$ $[\mathrm{g\,cm^{-2}}]$  & 5.24 & 18.0 \\
$M_{\text{fit}}$ $[M_{\odot}]$                 & 0.59 & 24.6 \\
$M_{\text{fit}}/M_*$                           & 1.97 & 1.23 \\
$M_{\text{fit}}/M_{\text{tot}}$                & 0.18 & 0.21 \\
point-mass $r_{\text{peri}}$ $[\mathrm{au}]$   & 25   & 50 \\
\enddata
\tablecomments{The point-mass rows place $M_{\text{tot}}$ at the origin and are
given for comparison. All entries follow from Table~\ref{tab:fiducial} and will
change with the adopted parameters.}
\end{deluxetable}

For the wide launch, the overestimate relative to $M_*$ is a factor of $5.1$ for
the low-mass system and $2.6$ for the high-mass one, while both return about
half of the total mass. For the deep launch, the overestimate falls to factors
of $2.0$ and $1.2$, and the fit returns about one fifth of the total mass. The
bias is smaller for the deep launch because a parcel that turns closer to the
star has less envelope mass interior to its path. A streamer that reaches the
disk therefore gives the more reliable estimate of $M_*$. The bias is larger in
the low-mass case for both launches, even though its envelope is much less
massive. What matters is the envelope mass interior to the path relative to
$M_*$, which is larger for its smaller $f_*$ and steeper profile. When applied
to real systems, the bias introduced by the point-mass assumption will depend on
the evolutionary stage of the source rather than on the mass of the star it is
forming.

The choice of a fixed central mass also changes the predicted landing radius. A
point-mass streamline computed with $M_{\text{tot}}$ places the pericenter too
far in, by factors of $2.3$ (low mass) and $2.5$ (high mass) for the wide
launch, and by factors of $5.7$ and $4.9$ for the deep launch. One computed with
$M_*$ alone places it too far out, by factors of $3.8$ and $2.6$ for the wide
launch, and of $2.0$ and $1.2$ for the deep launch. A streamline model that
adopts either mass in advance, instead of fitting it, therefore misplaces the
radius at which the material joins the disk.

\subsection{Radiation in the high-mass system}
\label{subsec:app_radiation}

With $\kappa = 0.5~\mathrm{cm^2\,g^{-1}}$ and $L_* = 10^5\,L_{\odot}$, the
Eddington factor is $\Gamma_0 = 0.19$. For the wide launch, the pericenter moves
outward from $2116$ to $2229$~au due to radiation pressure, an increase of $5$
percent, with $M_{\text{fit}}$ falling from $52.0$ to $49.6\,M_{\odot}$. For the
deep launch, the pericenter moves from $247$ to $284$~au, an increase of $15$
percent, and $M_{\text{fit}}$ falls from $24.6$ to $21.5\,M_{\odot}$. For the
low-mass system, $\Gamma_0 = 1.3\times10^{-4}$ and the effect is negligible.

Radiation is, therefore, the one ingredient that clearly distinguishes the two
regimes dynamically. For the adopted opacity, it is a correction of $5$ to $15$
percent in the high-mass case rather than a controlling term. This is consistent
with radiation hydrodynamic simulations of massive star formation, in which
radiation forces restrain the infall toward the disk and alter the accretion
rate without halting the inflow \citep{Peters2010, Kuiper2011,
KuiperHosokawa2018}.

These numbers scale with the adopted opacity, since $\Gamma_0 \propto \kappa$,
and $\kappa$ can be changed directly in the model. The mean opacities of
\citet{Semenov2003} reach a few $\mathrm{cm^2\,g^{-1}}$ for dust warmer than
about $100$~K. As an example, $\kappa = 2~\mathrm{cm^2\,g^{-1}}$ gives
$\Gamma_0 = 0.77$, and the pericenter then moves outward by $24$ percent in the
wide launch and by $89$ percent in the deep launch.

The previous results are for a case where the radial profile is flat ($s = 0$).
From Section~\ref{subsec:radiation}, a steeper profile would remove most of the
effect for the wide launch and about half of it for the deep launch.

\subsection{Drag and the survival of streamers}
\label{subsec:app_drag}

The swept envelope columns are $\Sigma_{\text{swept}} = 0.71$ and
$4.56~\mathrm{g\,cm^{-2}}$ for the low- and high-mass systems in the wide
launch, and $5.24$ and $18.0~\mathrm{g\,cm^{-2}}$ in the deep launch. These are
line integrals along the trajectory and are challenging to compare to
observations since column determinations are inherently beam-averaged. For the
high-mass envelope, the average surface density in a cylinder centered on the
star is as large as $12.3~\mathrm{g\,cm^{-2}}$ for an aperture of $4000$~au in
diameter, but falls to $2.8~\mathrm{g\,cm^{-2}}$ in a diameter matching the
envelope itself, the latter being close to the mean surface density
$M_{\text{tot}}/\pi R_{\text{env}}^2 = 3.4~\mathrm{g\,cm^{-2}}$. Values on the
order of a few $\mathrm{g\,cm^{-2}}$ on scales of several $10^3$~au are expected
for the formation of massive stars \citep{KM2008}, as observed in
high-resolution images of protoclusters
\citep[e.g.,][]{DiazGonzalez2023,Xu2026a}.

By Equation~\eqref{eq:dh_exact}, a streamer loses less than ten percent of its
angular momentum only if
\begin{equation}
    \label{eq:sigma_survive}
    \Sigma_s \gtrsim 10\,\alpha\,\Sigma_{\text{swept}} .
\end{equation}
The required column depends on the drag efficiency, which spans
$\alpha \sim 5\times10^{-3}$ to $0.4$ (Section~\ref{subsec:drag_model}).

\begin{deluxetable}{ccc}
\tablecaption{Minimum streamer column $\Sigma_s$ required for the streamer to
lose less than ten percent of its angular momentum in the wide launch, from
Equation~\eqref{eq:sigma_survive}. \label{tab:survive}}
\tablehead{
\colhead{$\alpha$} & \colhead{Low mass} & \colhead{High mass} \\
\colhead{} & \colhead{$[\mathrm{g\,cm^{-2}}]$} & \colhead{$[\mathrm{g\,cm^{-2}}]$}
}
\startdata
$0.375$ (sphere)      & 2.5  & 16.3 \\
$0.05$                & 0.34 & 2.2  \\
$0.005$ (long stream) & 0.034 & 0.22  \\
\enddata
\tablecomments{For the deep launch the entries are larger by factors of $7.4$
(low mass) and $3.9$ (high mass).}
\end{deluxetable}

Comparing the columns $\Sigma_s$ of a few streamers in the literature with those
in Table \ref{tab:survive}, one obtains a wide range, from $6\times10^{-3}$ g
cm$^{-2}$ for Per-emb-2 \citep{Pineda2020} to 0.3 g cm$^{-2}$ for MGM512
\citep[also a low-mass protostar,][]{Caccia2024}, and 2.2 g cm$^{-2}$ in the
massive protostellar system W33A-MM1 \citep{Izquierdo2018}. Per-emb-2 lies below
every low-mass entry of the table, MGM512 is close to the entry for
$\alpha = 0.05$, and W33A-MM1 matches the high-mass entry for $\alpha = 0.05$.
Taken at face value, this would mean that some observed streamers are strongly
braked and do not follow ballistic trajectories at all, but detailed
observational studies need to address this possibility on a case by case basis.

Three resolutions are possible, and we cannot presently choose between them. The
drag efficiency may be far below the spherical value, as the stream geometry of
Section~\ref{subsec:drag_model} suggests, since a coherent flow moving along its
own length presents only its leading tip to undisturbed gas. The observed
streamer densities may be lower limits since they are averages over a beam that
is larger than the stream width. Or observed streamers may indeed be
decelerated, and the ballistic fits succeed because they are applied over a
short arc where a braked trajectory is not easily distinguished from a ballistic
one.

\section{Model reach and limitations}
\label{sec:discussion}

\subsection{Improvements of this model}

The mass returned by a Keplerian fit of the type of \citet{Mendoza2009} is
neither the protostellar mass nor the total mass of the system, but rather an
intermediate value weighted along the path that the parcel takes. For the two
systems considered here, it exceeds the true $M_*$ and falls short of
$M_{\text{tot}}$ by the factors given in Table~\ref{tab:results}. The practical
consequence is that protostellar masses inferred from streamer kinematics, under
the assumption of a purely gravitational pull from a point mass, are upper
limits on $M_*$ when radiation pressure is weak, and lower limits on
$M_{\text{tot}}$, with the size of the discrepancy mainly set by the stellar
mass fraction $f_*$, the envelope density index $p$, the pericenter distance,
and the relative importance of radiation pressure and hydrodynamic drag. Higher
$f_*$ and steeper $p$ values make the model converge to the point-mass limit.

An important consequence of the inclusion of a distributed envelope in our model
is that, for a given initial angular momentum, it widens the streamer
trajectory, increases the pericenter radius, and decreases the radial
velocity\footnote{Radial with respect to the central protostar within the model
plane, not with respect to an observer.} compared to the point-mass model. The
cases where the protostellar envelope is massive compared to the protostellar
mass ($f_* \ll 1$) are highly relevant for improving current modeling of
accretion streamers in high-mass protostars, as well as Class 0 and I low-mass
protostars. As mentioned earlier, the former spend most of their lifetimes
deeply embedded in massive envelopes \citep{Motte2018,Beuther2025}, regardless
of the debated prevalence of inner, compact accretion disks
\citep{BeltranDeWit2016}. Similarly, young low-mass protostars have relatively
massive envelopes too, compared to their central objects and their accretion
disks \citep{Pineda2023,Tobin2024}.

In our model, radiation pressure is the only ingredient that is qualitatively
different between low- and high-mass protostars. It acts as a central force
opposite to gravity; therefore, it effectively decreases the gravitational pull.
For the extreme case of an Eddington factor $\Gamma_0 \approx 1$, it increases
the pericenter radius by up to $40$ and $179$ percent for the wide and deep
(high- and low-angular momentum) launches, respectively (see Table
\ref{tab:radiation}). The main factor behind this difference is the envelope
mass interior to the pericenter, whose attraction radiation does not offset.
This mass is smaller for the deep launch, so radiation removes a larger fraction
of the net attraction (see Section \ref{subsec:radiation}).

When applied to real observations, radiation pressure will matter the most for
massive protostars with high luminosity. Interestingly, its effect is also
increased in systems where the mass distribution is dominated by the protostar
($f_* \lesssim 1$), compared to envelope-dominated systems. In extreme cases,
radiation pressure can leave the streamer parcel unbound, so that it escapes
after pericenter passage, an effect that could potentially apply to evolved
massive young stars without a significant gaseous envelope.

The final element introduced in this work is hydrodynamic drag. In contrast to
the effects of the distributed envelope mass and radiation pressure, drag can
decrease the parcel's angular momentum and even cause the streamer to spiral
inward to the central object (see Section \ref{subsec:drag}). Hydrodynamic drag
could potentially explain streamers that appear to feed the inner disk or even
the central protostar directly \citep{Olguin2025}. However, specific modeling of
such systems is needed. The importance of drag in real observations will mainly
depend on the contrast of the streamer to the envelope column
(Equation~\ref{eq:sigma_survive}) and on the dimensionless efficiency $\alpha$
(Equation~\ref{eq:alpha_def}).

\subsection{Limitations}

Overall, the additions to the accretion streamer model presented in this work
will allow for better determinations of their orbital parameters, flow rates,
and the relevant masses. The model is bounded by the assumptions of
Section~\ref{subsec:assumptions}: spherical symmetry, a static envelope, no
pressure forces, and a single streamline. Three further limitations are worth
stating.

\begin{enumerate}
    \item \textbf{No disk.} A parcel is followed to its pericenter through the
    envelope alone, but one whose path meets the disk first would be intercepted
    there, and the quantities evaluated at pericenter would not apply to it.
    This concerns trajectories that turn within a few $R_{\text{in}}$, such as
    the deep launch of Section~\ref{sec:params}.

    \item \textbf{No magnetic fields.} Their dynamical importance in star
    formation is debated. There are indications that massive star-forming
    regions are dominated by gravity, with the magnetic field dragged by the
    mass flow \citep{Wang2020,Sanhueza2025,Xu_W33A}. The field could be more
    important in low-mass systems \citep{Tsukamoto2023,Huang2026}.

    \item \textbf{Drag efficiency.} The drag efficiency $\alpha$ is poorly
    constrained. Section~\ref{subsec:app_drag} shows that its relative
    importance will vary depending on the contrast of the streamer to the
    envelope columns. In the model, the streamer trajectory is set during its
    first passage, but most observations are time snapshots where streamers have
    already shaped their trajectory. Some conceptual extrapolations will
    therefore be needed when applying this model to actual observational data.
\end{enumerate}

\section{Conclusions}
\label{sec:conclusions}

We have presented a model for accretion streamers that is a first improvement on
the ballistic streamline model widely used in star formation studies. It
replaces the central point mass with a distributed envelope and adds radiation
pressure and hydrodynamic drag. It still rests on important simplifying
assumptions and has the limitations discussed in Section~\ref{sec:discussion}.
The model is available in the public code \textsc{bstream}. Our main conclusions
are the following.

\begin{enumerate}
    \item The trajectory of a streamer in a distributed protostellar envelope,
    including the effects of radiation pressure and hydrodynamic drag, depends
    on six dimensionless parameters: the stellar mass fraction $f_*$, the
    core-to-envelope radius ratio $\varepsilon$, the density profile index $p$,
    the Eddington factor $\Gamma_0$, the radiation pressure radial index $s$,
    and the drag parameter $D$. Absolute masses and radii enter only through the
    units.

    \item A Keplerian (point-mass) streamline fit returns a mass intermediate
    between the stellar mass $M_*$ and the total stellar plus envelope mass
    $M_{\text{tot}}$. For the systems considered here, it overestimates $M_*$ by
    factors of $1.2$ to $5$ and underestimates $M_{\text{tot}}$ by factors of
    two to five. The bias is smallest for streamers that turn close to the
    protostar. Its amount is mainly set by the evolutionary state of the source
    through $f_*$, and secondarily by the relative importance of the radiation
    and drag terms.

    \item Radiation pressure offsets the gravity of the star but not that of the
    envelope. Its effect is largest where the enclosed envelope mass is
    smallest, which is at the deepest pericenters.

    \item Drag is the only term that removes angular momentum. The amount lost
    depends only on the envelope column swept along the path relative to the
    column of the streamer, scaled by the drag efficiency.

    \item The pericenter alone does not determine the model. Three pairs of
    parameters reproduce it exactly, and the pair $f_*$ against $p$ is the
    hardest to separate. An independent measurement of the protostellar mass
    resolves it.
\end{enumerate}

\begin{acknowledgments}
R.~G.-M.~acknowledges support from UNAM PAPIIT project IN105225. J.~E.~P.~is
supported by the Max-Planck Society. The authors used Claude (Anthropic; Fable 5.2, Opus 5.5) for copyediting, developing \textsc{bstream} and the figure scripts, and verifying table values. The physical model, choice of parameters, and interpretation are solely the authors', who reviewed all outputs and take full responsibility for the article.
\end{acknowledgments}

\software{\textsc{bstream} (this work),
          NumPy \citep{Harris2020}, SciPy \citep{Virtanen2020},
          Matplotlib \citep{Hunter2007}}

\appendix

\section{Closed-form potential for the broken power-law envelope}
\label{app:potential}

The effective potential satisfying
$\dd\Phi/\dd r = G\left[M_*(1-\Gamma) + M(r)\right]/r^2$, with $M(r)$ given by
Equation~\eqref{eq:menc} and $\Gamma(r)$ by Equations~\eqref{eq:gamma}
and~\eqref{eq:eta}, is elementary in each of the three radial zones. We give it
here in full, since the turning-point condition of Equation~\eqref{eq:turning}
then yields the pericenter without integrating a trajectory.

We write $x = r/R_{\text{in}}$ and
$x_{\text{env}} = R_{\text{env}}/R_{\text{in}}$, fix $\Phi \to 0$ as
$r \to \infty$, and separate the potential into a stellar, a radiative, and an
envelope term,
\begin{equation}
    \label{eq:phi_split}
    \Phi = -\frac{G M_*}{r} + \Phi_{\text{rad}} + \Phi_{\text{env}} .
\end{equation}
The radiative term is
\begin{equation}
    \label{eq:phi_rad}
    \Phi_{\text{rad}}(x) = \frac{G M_* \Gamma_0}{R_{\text{in}}}
    \begin{cases}
        \dfrac{1}{x} - \dfrac{s}{1+s} & x \le 1, \\[10pt]
        \dfrac{x^{-(1+s)}}{1+s} & x > 1,
    \end{cases}
\end{equation}
which reduces to $G M_* \Gamma_0/r$ at every radius for a gray opacity, $s = 0$.
With $\Phi_{\text{in}} = G M_{\text{in}}/R_{\text{in}}$, the envelope term is
\begin{equation}
    \label{eq:phi_env}
    \Phi_{\text{env}}(x) =
    \begin{cases}
        \Phi_{\text{in}} \left[ \tfrac{1}{2}x^2 + c_1 \right] & x \le 1, \\[6pt]
        \Phi_{\text{in}} \left[ -\dfrac{a_p}{x} + b_p\, g_p(x) + c_2 \right] & 1 < x \le x_{\text{env}}, \\[10pt]
        -\dfrac{G M_{\text{env}}}{R_{\text{in}}\, x} & x > x_{\text{env}},
    \end{cases}
\end{equation}
where the coefficients of the mass growth function
$\mathcal{M}_p(x) = a_p + b_p x^{3-p}$ of Equation~\eqref{eq:mass_growth} are
\begin{equation}
    b_p = \frac{3}{3-p}, \qquad a_p = 1 - b_p = -\frac{p}{3-p}
    \qquad (p \neq 3),
\end{equation}
and
\begin{equation}
    \label{eq:g_p}
    g_p(x) =
    \begin{cases}
        \dfrac{x^{2-p}}{2-p} & p \neq 2, \\[8pt]
        \ln x & p = 2 .
    \end{cases}
\end{equation}

The constants $c_1$ and $c_2$ follow from requiring $\Phi_{\text{env}}$ to be
continuous at $x = x_{\text{env}}$ and at $x = 1$. Matching at the outer
boundary gives
\begin{equation}
    c_2 = -\frac{\mathcal{M}_p(x_{\text{env}})}{x_{\text{env}}}
          + \frac{a_p}{x_{\text{env}}} - b_p\, g_p(x_{\text{env}}),
\end{equation}
and matching at the core boundary gives
\begin{equation}
    c_1 = -a_p + b_p\, g_p(1) + c_2 - \tfrac{1}{2} .
\end{equation}

For the singular case $p = 3$, where $\mathcal{M}_3(x) = 1 + 3\ln x$, the middle
branch of Equation~\eqref{eq:phi_env} is replaced by
\begin{equation}
    \Phi_{\text{env}}(x) = \Phi_{\text{in}}
    \left[ -\frac{4 + 3\ln x}{x} + c_2 \right],
    \qquad 1 < x \le x_{\text{env}},
\end{equation}
and the same two matching conditions give
\begin{equation}
    c_2 = \frac{3}{x_{\text{env}}}, \qquad c_1 = c_2 - \frac{9}{2} .
\end{equation}

The potential $\Phi$ and its first derivative are continuous. Its second
derivative is discontinuous at $R_{\text{env}}$, where the density of
Equation~\eqref{eq:density} drops to zero. This does not affect the integration,
which depends only on $M(r)$, but it does require that turning points be sought
branch by branch.

Given $E$ and $h$ from the initial conditions, the pericenter is the smallest
root of $E - \Phi(r) - h^2/2r^2 = 0$. We locate it with Brent's method applied
separately within each zone, which is faster than trajectory integration by
several orders of magnitude and is the basis of the verification described in
Section~\ref{subsec:numerics}.

\bibliographystyle{aasjournalv7}
\bibliography{references}

\end{document}